\documentclass[10pt,english,prd,superscriptaddress,nofootinbib,preprintnumbers,floatfix]{revtex4}
\usepackage[latin1]{inputenc}
\usepackage[T1]{fontenc}
\usepackage{lmodern}
\usepackage{amsmath}
\usepackage{amssymb}
\usepackage{graphicx}
\usepackage{float}
\usepackage{esint}
\usepackage{dcolumn}
\usepackage{babel}
\usepackage{csquotes}
\usepackage{color}
\usepackage{caption}
\usepackage{subcaption}
\usepackage{slashed}
\usepackage{simplewick}
\usepackage{tikz-feynman}
\usepackage[]{tikz-feynman}
\usepackage{amsmath,latexsym}
\usepackage{ragged2e}
\usepackage{orcidlink}

\usepackage{cancel}

\usepackage{hyperref}
\hypersetup{
    colorlinks,
    citecolor=blue,
    filecolor=green,
    linkcolor=purple,
    urlcolor=red,
}

\usepackage{slashed}

\usepackage{hyperref}
\hypersetup{colorlinks,breaklinks,
			citecolor=[rgb]{0,0.0,1.0},
            urlcolor=[rgb]{0.0,0.0,1.0},
            linkcolor=[rgb]{0,0.5,0.9}}

\begin{document}

\title{Fractonic Sources of Black Strings and Wormholes in Rastall Gravity}

\author{G. Alencar \orcidlink{0000-0002-3020-4501}}
\email{geova@fisica.ufc.br }
\affiliation{Departamento de F\'{i}sica, Universidade Federal do Cear\'{a}, Caixa Postal 6030, Campus do Pici, 60455-760 Fortaleza, Cear\'{a}, Brazil}
\author{T. M. Crispim \orcidlink{0009-0004-6604-4695}}
\email{tiago.crispim@fisica.ufc.br} 
\affiliation{Departamento de F\'{i}sica, Universidade Federal do Cear\'{a}, Caixa Postal 6030, Campus do Pici, 60455-760 Fortaleza, Cear\'{a}, Brazil}

\author{C. R. Muniz}
\email{celio.muniz@uece.br}
\affiliation{Universidade Estadual do Cear\'{a}, FECLI, 63.502-253, Iguatu, CE, Brazil}
\begin{abstract}
We investigate black strings and wormholes supported by stress-energy tensors derived from a Maxwell-like fracton gauge theory. Static electric configurations in flat spacetime generate distinct anisotropic stress patterns under cylindrical and spherical symmetries, which are incorporated as effective sources in Rastall gravity. In the cylindrical sector, compatibility of the gravitational field equations selects two discrete values of the Rastall parameter. One branch describes a black string with a regular nonextremal Killing horizon shielding a spacelike curvature singularity and an exterior approaching a radial Kasner--Levi-Civita vacuum. The other exhibits a static inner region bounded by a cosmological-type horizon. Within a spherical power-law metric ansatz, we obtain a continuous family without a throat and two traversable wormhole branches. The latter reproduce Lobo's ultrastatic phantom wormhole in general relativity and a particular member of Zaslavskii's family with conical spatial asymptotics in Rastall gravity. The pressure relations underlying these wormholes, originally introduced phenomenologically, emerge from the fractonic stresses and their compatibility with the gravitational equations. Both geometries inherit their radial null energy condition violation from the spherical electric configuration. These results reveal how the tensorial structure of a higher-rank gauge field constrains the causal and asymptotic properties of gravitational solutions.

\end{abstract}

\maketitle

\section{Introduction}
\label{intro}

Fractons are unconventional excitations whose motion is constrained by
conservation laws extending beyond the usual conservation of charge. In
their simplest realizations, conservation of the dipole moment prevents an
isolated charge from moving freely, while more general multipole
conservation laws can restrict excitations to lower-dimensional
submanifolds. Originally identified in lattice models and topologically
ordered phases, these systems have developed into a broader framework
encompassing higher-rank gauge theories, subsystem symmetries, elasticity
duality, hydrodynamics, and generalized notions of charge conservation
\cite{Chamon2005,VijayHaahFu2016,Pretko2017,
Pretko2018Gauge,NandkishoreHermele2019,PretkoChenYou2020,
GromovRadzihovsky2024}. One of the central lessons of this development is
that restricted mobility need not be imposed kinematically: it may arise
from the gauge structure and the associated conservation laws of the
underlying field theory.

A continuum description of this physics is naturally provided by
higher-rank gauge fields. In contrast with ordinary electrodynamics, where
the gauge potential is a vector, fractonic theories typically involve
tensorial gauge potentials and generalized electric and magnetic fields
\cite{Pretko2017Gauge,Pretko2018Gauge}. This analogy with Maxwell theory
has proved particularly useful because it allows familiar field-theory
concepts---gauge invariance, field strengths, conserved currents, and
stress-energy---to be extended to systems with multipole conservation.
Among the relativistic formulations proposed along these lines, the
Maxwell-like theory developed by Bertolini and Maggiore is especially
suited to the present problem \cite{BertoliniMaggiore2022}. Its fundamental
field is a symmetric rank-two potential, and its static electric sector
admits a direct stress-energy description. Owing to the tensorial
character of the gauge field, the resulting stress tensor is generally
anisotropic even for configurations possessing a high degree of spatial
symmetry.

The relation between fractonic gauge theories and spacetime geometry has
also become an active subject of investigation. Connections with
linearized gravity and emergent gravitational behavior were recognized
early in the development of higher-rank gauge theories
\cite{Pretko2017Gravity,BlasiMaggiore2022}. More recently, fractonic
symmetries and gauge fields have been formulated on nontrivial geometrical
backgrounds, revealing that curvature can interfere directly with
multipole conservation and with the realization of higher-rank gauge
symmetries
\cite{JainJensen2022,BidussiEtAl2022,PenabenitezEtAl2023,
PenabenitezSalgado2024,AfxonidisEtAl2024,AfxonidisEtAl2025,HartongEtAl2025}.
These studies make clear that passing from a flat-space fracton theory to
a genuinely dynamical curved spacetime is not equivalent to replacing
ordinary derivatives by covariant ones. The allowed gauge structure
depends on the geometry, and fully covariant constructions may require
additional ingredients or restrictions on the background.

We solve the static electric equations in Minkowski spacetime and use the resulting stress tensors as prescribed gravitational sources. This fixes the principal pressures, their ratios, and their dependence on the radial coordinate of the flat-space configuration. In spherical symmetry the gravitational equations also determine the relation between this coordinate and the areal radius. Comparing the branches in areal coordinates then reveals how the same electric stress pattern acquires different physical density profiles.

Rastall gravity provides a simple framework in which to investigate this
question. Rastall proposed replacing the standard local conservation law
for the matter energy-momentum tensor by a curvature--matter exchange
relation \cite{Rastall1972,Rastall1976}. The field equations can be
rewritten in Einstein-like form with a conserved effective source, a
feature that has generated considerable discussion concerning the
physical distinction between Rastall gravity and general relativity
\cite{Visser2018,Darabi2018,VeltenCarames2021,Golovnev2024}. Here the prescribed tensor $T_{\mu\nu}$ carries the electric stresses, while its conserved Einstein source $\widetilde T_{\mu\nu}$ determines the geometry. The Rastall trace term shifts the individual principal pressures and leaves all null contractions unchanged. This makes it possible to track the origin of the radial tension required at a spherical throat.

We explore cylindrical and spherical reductions of the same Maxwell-like
gauge theory. Static cylindrical spacetimes form a classical sector of
general relativity, ranging from the Levi--Civita vacuum geometry to
configurations describing cosmic strings and black strings
\cite{LeviCivita1919,Lemos1995,LemosZanchin1996,
BronnikovSantosWang2020,RacskoGergely2023}. Cylindrical solutions have
also been studied in Rastall gravity
\cite{ShamirYaqootMustafa2021,MalikEtAl2023}. The source considered here
differs from the matter sectors usually employed in such constructions.
The decaying static electric configuration is generated by a
logarithmic potential and gives rise to an anisotropic stress tensor
with a coordinate dependence proportional to $r^{-4}$, in which the longitudinal direction is distinguished from the radial and azimuthal ones. Within the cylindrical ansatz adopted here, compatibility of this prescribed source with the complete gravitational
system restricts the metric exponent to two discrete values and
correspondingly selects two values of the Rastall parameter.

The two cylindrical branches have different causal character. The branch
with a static exterior contains a regular nonextremal Killing horizon
separating that exterior from a nonstatic interior with a spacelike
curvature singularity at $r=0$. It can therefore be interpreted as a
black-string geometry. Its exterior differs qualitatively from the
familiar anti-de Sitter black strings of Lemos
\cite{Lemos1995,LemosZanchin1996}. Although the fractonic source decays
with increasing radius, the spacetime approaches neither Minkowski nor
anti-de Sitter space. Instead, the far-field geometry approaches a
Ricci-flat radial Kasner--Levi-Civita vacuum. The vacuum Kasner relations
are already encoded in the homogeneous large-radius sector, while the
compatibility conditions of the full sourced problem select the
particular members of that vacuum family realized by the exact
cylindrical solutions.

The spherical reduction produces a different anisotropic source,
characterized in the flat-space coordinate by a density proportional to
$r^{-6}$ and by the pressure relations
$p_r=-5\rho_F/3$ and $p_t=\rho_F/3$. The radial null energy condition is
therefore already violated by the original fracton-derived tensor. This
makes the spherical sector naturally relevant to traversable wormholes.
Since the seminal construction of Morris and Thorne, wormhole geometries
have provided a useful arena for studying anisotropic matter, radial
tension, and violations of the standard energy conditions
\cite{MorrisThorne1988,Visser1995,Lobo2005,Lobo2017}. A substantial
literature has subsequently examined whether modified gravitational
dynamics can change the matter requirements associated with a regular
throat.

Traversable wormholes have also been investigated specifically in Rastall
gravity using anisotropic fluids, thin shells, scalar fields, and
phenomenological equations of state
\cite{Moradpour2017,RastallThinShell2020,
BronnikovRastall2021,RastallWormhole2023,
Sadeghnezhad2024,ParsaeiRastgoo2026,
ChaudharyMauryaKumar2026}. The spherical electric configuration fixes both principal pressure ratios before the gravitational equations are solved. In general relativity they select the $\omega=-5/3$ member of Lobo's constant-redshift family \cite{Lobo2005}. Lobo obtained the geometry by prescribing a phantom radial equation of state. Here the eigenvalues of the electric Hessian also account for the accompanying tangential pressure.

A second wormhole arises in a degenerate sector of the spherical Rastall
equations, where the radial equation ceases to determine the metric
function algebraically and an additional homogeneous contribution becomes
available. The remaining equations select
$\lambda=7/8$ together with the normalization
$S_Fh_0^2=6/11$, while the surviving integration constant generates a
regular throat. In areal coordinates the resulting geometry is not
asymptotically flat: its spatial sections approach a cone with a
solid-angle deficit, while the temporal component retains a nontrivial
large-radius scaling. The spherical system also contains a continuous
nondegenerate power-law family without a throat. The value $\lambda=7/8$ thus characterizes the degenerate branch in which the additional integration constant enables the formation of the conical wormhole throat.

The conical wormhole belongs to the exact family of phantom-energy geometries obtained by Zaslavskii \cite{Zaslavskii2005}, who introduced a specific relation between the radial and tangential equations of state to achieve analytical integrability. In our construction, this relation emerges from the spherical electric stresses and the compatibility conditions of the gravitational equations, which also fix the solid-angle deficit. Together with the recovery of Lobo's ultrastatic wormhole, this result provides a common field-theoretical motivation
for the anisotropic equations of state underlying two classical phantom-wormhole families. The cylindrical and spherical solutions occur at distinct gravitational couplings. Their common field-theoretical input is the relation between the electric Hessian and the principal stresses. In the cylinder this relation fixes the longitudinal scaling through the conservation equation. In the sphere it determines the radial null tension and, together with the gravitational branch conditions, selects the two wormhole geometries.

The paper is organized as follows. In Sec.~\ref{sec:fracton} we introduce
the Maxwell-like fracton theory and derive, in a common framework, the
cylindrical and spherical stress-energy tensors used throughout the work.
Section~\ref{sec:rastall} presents the Rastall equations and the associated
conserved effective source. The exact cylindrical solutions are
constructed in Sec.~\ref{sec:solution}; their horizon structure and causal
extension are then analyzed, followed by the study of curvature and
Kasner--Levi-Civita asymptotics. In Sec.~\ref{sec:wormhole} we turn to the
spherical sector, classify the power-law branches, and analyze the two
branches that contain traversable wormhole throats, including their
geometry, asymptotic behavior, energy conditions, and embedding
properties. Section~\ref{sec:conclusions} summarizes the main results.
Throughout this work we use units $c=8\pi G=1$ and metric signature
$(-,+,+,+)$.

\section{Maxwell-like fracton theory and symmetry-reduced sources}
\label{sec:fracton}

We begin with the Maxwell-like fracton gauge theory developed in
Ref.~\cite{BertoliniMaggiore2022}, whose structure is closely related to
earlier symmetric-tensor formulations of fractonic and gravitational
degrees of freedom \cite{BlasiMaggiore2022}. The fundamental gauge
potential is a symmetric rank-two tensor,
\begin{equation}
    A_{\mu\nu}=A_{\nu\mu},
\end{equation}
transforming according to
\begin{equation}
    \delta A_{\mu\nu}
    =
    \partial_\mu\partial_\nu\Lambda .
\label{eq:gaugefracton}
\end{equation}
The second derivative in the gauge transformation is the basic feature
that distinguishes this theory from ordinary Maxwell electrodynamics and
is associated with the higher-moment conservation laws characteristic of
fractonic dynamics
\cite{Pretko2018Gauge,BertoliniMaggiore2022}.

We select the scalar-charge branch in the rest frame of a constant timelike unit vector $u^\mu$. The gauge-invariant condition $u^\alpha F_{\alpha[\mu\nu]}=0$ implies locally $A_{0\mu}=\partial_\mu A_0$ in this frame \cite{Maggiore2026}. For our static electric configurations one may take $A_{00}=0$, $A_{0i}=\partial_i A_0$, and $A_{ij}=0$ in Cartesian coordinates. The branch constraint removes the transverse vector sector with unbounded Hamiltonian in the unrestricted free theory. The static gradient potential satisfies the branch condition, and its remaining field equation is given below. The magnetic field vanishes, and the electric tensor in our normalization is

\begin{equation}
    E_{ij}
    =
    -2g_1\,\partial_i\partial_j A_0 ,
\label{eq:Eij}
\end{equation}
where $g_1$ is the coupling constant of the pure fractonic sector. We adopt
the physical normalization $g_1=-1$; an alternative normalization can be
absorbed, together with the integration constants of $A_0$, into the
positive source amplitudes introduced below.

For a purely electric configuration, the flat-space energy density and
spatial stresses of the Maxwell-like theory are
\cite{BertoliniMaggiore2022}
\begin{align}
    \rho_F
    &=
    \frac14 E_{ab}E^{ab},
\label{eq:rhofdef}
    \\
    T_{ij}
    &=
    \frac14\delta_{ij}E_{ab}E^{ab}
    -
    E_{ia}E_j{}^{a}.
\label{eq:Tfracton}
\end{align}
These expressions will be evaluated in an orthonormal spatial basis
adapted to each symmetry. The gravitational analysis therefore does not
begin from a phenomenological anisotropic fluid or from an equation of
state chosen to support a prescribed geometry. Instead, the relations
among the principal pressures follow from
Eqs.~\eqref{eq:Eij}--\eqref{eq:Tfracton} once the static fractonic field
equation has fixed the electric configuration.

Consider first a static cylindrically symmetric potential,
\begin{equation}
    A_0=A_0(r),
\end{equation}
where $r$ denotes the cylindrical radial coordinate of the flat-space
configuration. In the orthonormal basis
$(\hat r,\hat\phi,\hat z)$, the nonvanishing components of the Hessian are
\begin{equation}
    E_{\hat r\hat r}
    =
    -2g_1 A_0''(r),
    \qquad
    E_{\hat\phi\hat\phi}
    =
    -2g_1\frac{A_0'(r)}{r},
    \qquad
    E_{\hat z\hat z}=0 .
\label{eq:Ecomponents}
\end{equation}
The $0i$ equation inherited from the full covariant theory imposes the single-divergence constraint
\begin{equation}
    \partial_jE^{ij}=0 ,
\label{eq:fractonGauss}
\end{equation}
which in cylindrical symmetry reduces to
\begin{equation}
    A_0'''
    +\frac{1}{r}A_0''
    -\frac{1}{r^2}A_0'
    =0 .
\label{eq:A0cyl}
\end{equation}
Its general solution is
\begin{equation}
    A_0(r)=A+B\ln(r/r_*)+Cr^2 .
\label{eq:A0cylgeneral}
\end{equation}
The additive constant $A$ does not contribute to the electric tensor,
whereas the $Cr^2$ term generates a nondecaying background. Since we are
interested in a localized configuration whose field decreases with
increasing $r$, we retain the logarithmic branch,
\begin{equation}
    A_0(r)=B\ln (r/r_*) .
\label{eq:A0log}
\end{equation}

Substitution into Eq.~\eqref{eq:Ecomponents} gives electric components of
equal magnitude and opposite sign,
\begin{equation}
    E_{\hat r\hat r}
    =
    -\frac{E_0}{r^2},
    \qquad
    E_{\hat\phi\hat\phi}
    =
    +\frac{E_0}{r^2},
    \qquad
    E_{\hat z\hat z}=0 ,
\label{eq:Ecyl}
\end{equation}
where the sign of $E_0$ depends on the integration constant $B$, while its
magnitude absorbs the corresponding normalization. The relative sign
between the radial and azimuthal components is fixed by the tensorial
electric field. From Eq.~\eqref{eq:Ecyl},
\begin{equation}
    E_{ab}E^{ab}
    =
    \frac{2E_0^2}{r^4},
\end{equation}
and hence
\begin{equation}
    \rho_F(r)
    =
    \frac{C_F}{r^4},
    \qquad
    C_F\equiv\frac{E_0^2}{2}>0 .
\label{eq:rhof}
\end{equation}
The stresses follow directly from Eq.~\eqref{eq:Tfracton},
\begin{equation}
    p_r=p_\phi=-\rho_F,
    \qquad
    p_z=+\rho_F .
\label{eq:eosfracton}
\end{equation}
Thus the cylindrical fracton-derived tensor can be written as
\begin{equation}
    T^\mu{}_\nu
    =
    \frac{C_F}{r^4}
    \operatorname{diag}(-1,-1,-1,+1),
\label{eq:Tfinalfracton}
\end{equation}
with trace
\begin{equation}
    T=T^\mu{}_\mu=-2\rho_F .
\label{eq:tracecyl}
\end{equation}

Two properties of Eq.~\eqref{eq:Tfinalfracton} will be relevant to the
cylindrical gravitational sector. The first is its $r^{-4}$ dependence in
the radial coordinate used to define the flat-space configuration. The
second is its longitudinal anisotropy: the $z$ direction carries a
positive pressure, while the radial and azimuthal pressures are negative.
Both properties are fixed before the gravitational equations are solved.
The original cylindrical source also obeys
\begin{equation}
    \rho_F+p_r
    =
    \rho_F+p_\phi
    =0,
    \qquad
    \rho_F+p_z
    =
    2\rho_F>0 ,
\label{eq:cylNECpreview}
\end{equation}
so that the null energy condition is satisfied, with saturation in the
radial and azimuthal directions.

We now repeat the construction under spherical symmetry. Let
\begin{equation}
    A_0=A_0(r),
\end{equation}
where $r$ is again the radial coordinate of the flat-space fractonic
configuration. In the orthonormal basis
$(\hat r,\hat\theta,\hat\phi)$, Eq.~\eqref{eq:Eij} gives
\begin{equation}
    E_{\hat r\hat r}
    =
    -2g_1 A_0''(r),
    \qquad
    E_{\hat\theta\hat\theta}
    =
    E_{\hat\phi\hat\phi}
    =
    -2g_1\frac{A_0'(r)}{r}.
\label{eq:Esphcomponents}
\end{equation}
The source-free equation \eqref{eq:fractonGauss}, evaluated in spherical
symmetry, becomes
\begin{equation}
    A_0'''
    +\frac{2}{r}A_0''
    -\frac{2}{r^2}A_0'
    =0 .
\label{eq:A0sph}
\end{equation}
Its general solution is
\begin{equation}
    A_0(r)
    =
    A+\frac{B}{r}+Cr^2 .
\label{eq:A0sphgeneral}
\end{equation}
The constant term again carries no electric field, while the quadratic
term describes a nondecaying background. We therefore retain
\begin{equation}
    A_0(r)=\frac{B}{r}.
\label{eq:A0sphfinal}
\end{equation}

The logarithmic field solves the vacuum equations off the cylindrical axis, and the inverse-radius field solves them off the spherical center. Distributionally, $\Delta_\perp\ln r=2\pi\delta^{(2)}(\mathbf{x}_\perp)$ and $\Delta(1/r)=-4\pi\delta^{(3)}(\mathbf{x})$. Since the electric constraint contains the gradient of the Laplacian, these extensions correspond to derivative sources. The exterior fields supply the stresses used below.

The resulting electric tensor has the fixed component ratio
\begin{equation}
    E_{\hat r\hat r}
    =
    \frac{2E_s}{r^3},
    \qquad
    E_{\hat\theta\hat\theta}
    =
    E_{\hat\phi\hat\phi}
    =
    -\frac{E_s}{r^3},
\label{eq:EsphericalFinal}
\end{equation}
where $E_s$ absorbs the normalization of the integration constant. It
follows that
\begin{equation}
    E_{ab}E^{ab}
    =
    \frac{6E_s^2}{r^6},
\end{equation}
and
\begin{equation}
    \rho_F(r)
    =
    \frac{S_F}{r^6},
    \qquad
    S_F\equiv\frac{3E_s^2}{2}>0 .
\label{eq:rhofsph}
\end{equation}
Using Eq.~\eqref{eq:Tfracton}, the principal pressures are
\begin{equation}
    p_r
    =
    -\frac53\rho_F,
    \qquad
    p_\theta=p_\phi
    =
    \frac13\rho_F .
\label{eq:eosfractonsph}
\end{equation}
The complete spherical source is therefore
\begin{equation}
    T^\mu{}_\nu
    =
    \frac{S_F}{r^6}
    \operatorname{diag}
    \left(
        -1,-\frac53,\frac13,\frac13
    \right),
\label{eq:Tfractonsph}
\end{equation}
with trace
\begin{equation}
    T=-2\rho_F .
\label{eq:tracesph}
\end{equation}

Although Eqs.~\eqref{eq:tracecyl} and~\eqref{eq:tracesph} have the same
trace, the two symmetry reductions generate different anisotropic stress
patterns. Their coordinate dependence also differs, changing from
$r^{-4}$ in the cylindrical configuration to $r^{-6}$ in the spherical
one. These powers refer at this stage to the flat-space radial coordinate
used in deriving the fractonic solutions. After gravitational coupling,
that coordinate need not coincide with an invariantly defined physical
radius; in the spherical sector, in particular, the areal radius will be
determined by the metric function $h(r)$.

The difference between the two sources is already visible in their null
energy conditions. For the spherical tensor,
\begin{equation}
    \rho_F+p_r
    =
    -\frac23\rho_F<0 ,
\label{eq:original-spherical-nec}
\end{equation}
whereas
\begin{equation}
    \rho_F+p_\theta
    =
    \rho_F+p_\phi
    =
    \frac43\rho_F>0 .
\end{equation}
Thus the radial NEC is violated by the original flat-space fractonic
source itself. As shown in the next section, the Rastall effective
redefinition leaves contractions with null vectors unchanged, so this
radial violation is inherited identically by the corresponding effective
source.

Equations~\eqref{eq:Tfinalfracton} and~\eqref{eq:Tfractonsph} provide the
two matter inputs for the gravitational analysis. They originate from the
same Maxwell-like gauge theory but encode distinct consequences of the
chosen spatial symmetry. We now introduce the Rastall field equations and
construct the corresponding conserved effective tensors, keeping them
explicitly distinct from the original fracton-derived sources.

\section{Rastall gravity and the effective-source construction}
\label{sec:rastall}

Having obtained the cylindrical and spherical stress-energy tensors directly
from the Maxwell-like fracton theory, we now introduce their gravitational
coupling. We adopt Rastall gravity, originally formulated as a modification
of the standard local conservation law for matter
\cite{Rastall1972,Rastall1976,VeltenCarames2021}. In the parametrization
used throughout this work, the field equations are written as
\begin{equation}
    R_{\mu\nu}
    -\frac{\lambda}{2}g_{\mu\nu}R
    =
    T_{\mu\nu},
\label{eq:rastall}
\end{equation}
where $\lambda$ is the Rastall parameter. The general-relativistic form is
recovered for $\lambda=1$, whereas $\lambda=1/2$ is singular in the
trace-reversed representation used below. At that value the original trace equation requires $T=0$, which excludes both nonzero electric sources.

Taking the trace of Eq.~\eqref{eq:rastall} gives
\begin{equation}
    (1-2\lambda)R=T,
\label{eq:rastalltrace}
\end{equation}
and hence, for $\lambda\neq1/2$,
\begin{equation}
    R=\frac{T}{1-2\lambda}.
\label{eq:Rtrace}
\end{equation}
Substituting this result back into Eq.~\eqref{eq:rastall}, the field
equations can be cast in Einstein form,
\begin{equation}
    G_{\mu\nu}
    =
    \widetilde T_{\mu\nu},
\label{eq:Einsteineffective}
\end{equation}
where
\begin{equation}
    \widetilde T_{\mu\nu}
    =
    T_{\mu\nu}
    +
    \frac{\lambda-1}{2(1-2\lambda)}
    g_{\mu\nu}T .
\label{eq:Teffective}
\end{equation}
The Bianchi identity then implies
\begin{equation}
    \nabla_\mu\widetilde T^\mu{}_\nu=0 .
\label{eq:effectiveconservation}
\end{equation}
By contrast, taking the divergence of Eq.~\eqref{eq:rastall} yields
\begin{equation}
    \nabla_\mu T^\mu{}_\nu
    =
    \frac{1-\lambda}{2}\nabla_\nu R ,
\label{eq:rastallconservation}
\end{equation}
so that the original matter tensor is not covariantly conserved for a
generic Rastall parameter.

The distinction between $T_{\mu\nu}$ and
$\widetilde T_{\mu\nu}$ will be kept explicit throughout the analysis.
The former carries the stress-energy structure obtained from the
Maxwell-like fracton theory in Sec.~\ref{sec:fracton}, whereas the latter
is the conserved source of the Einstein tensor in
Eq.~\eqref{eq:Einsteineffective}. The possibility of interpreting this
Einstein-like representation as a redefinition of the matter sector, and
its implications for the relation between Rastall gravity and general
relativity, have been discussed from different perspectives
\cite{Visser2018,Darabi2018,Golovnev2024}. We shall use
Eq.~\eqref{eq:Teffective} as an effective coupling prescription, without
requiring a resolution of that interpretational question.

The flat-space gauge theory determines the stress components. In the curved solution their divergence is evaluated with the metric connection and obeys Eq.~\eqref{eq:rastallconservation} as a consequence of the gravitational equations.

An immediate consequence of Eq.~\eqref{eq:Teffective} is particularly
useful for the energy-condition analysis. For any null vector $k^\mu$,
\begin{equation}
    g_{\mu\nu}k^\mu k^\nu=0,
\end{equation}
and therefore
\begin{equation}
    \widetilde T_{\mu\nu}k^\mu k^\nu
    =
    T_{\mu\nu}k^\mu k^\nu .
\label{eq:NECinvariance}
\end{equation}
Thus the Rastall trace correction cannot change the null energy condition:
any null direction that satisfies, saturates, or violates the NEC for the
original fracton-derived tensor does the same for the effective source.
This identity will be useful when comparing the cylindrical and spherical
sectors below.

Both sources derived in Sec.~\ref{sec:fracton} have the same trace,
\begin{equation}
    T=-2\rho_F,
\label{eq:commontrace}
\end{equation}
despite their different pressure anisotropies and radial dependence. For
the cylindrical source,
\begin{equation}
    T^\mu{}_\nu
    =
    \rho_F
    \operatorname{diag}(-1,-1,-1,+1),
    \qquad
    \rho_F=\frac{C_F}{r^4},
\label{eq:cylsource-repeat}
\end{equation}
Eq.~\eqref{eq:Teffective} gives
\begin{equation}
    \widetilde T^t{}_t
    =
    \widetilde T^r{}_r
    =
    \widetilde T^\phi{}_\phi
    =
    -\frac{\lambda}{2\lambda-1}\rho_F ,
\label{eq:Teff-cyl-trans}
\end{equation}
while the longitudinal component is
\begin{equation}
    \widetilde T^z{}_z
    =
    \frac{3\lambda-2}{2\lambda-1}\rho_F .
\label{eq:Teff-cyl-long}
\end{equation}
The effective energy density and principal pressures are therefore
\begin{align}
    \widetilde\rho
    &=
    \frac{\lambda}{2\lambda-1}\rho_F,
    \label{eq:rhoeffcyl}
    \\
    \widetilde p_r
    =
    \widetilde p_\phi
    &=
    -\frac{\lambda}{2\lambda-1}\rho_F,
    \label{eq:preffcyl}
    \\
    \widetilde p_z
    &=
    \frac{3\lambda-2}{2\lambda-1}\rho_F .
\label{eq:pzeffcyl}
\end{align}
The trace contribution preserves the equality between the radial and
azimuthal pressures while modifying the longitudinal stress relative to
them. Consistently with Eq.~\eqref{eq:NECinvariance},
\begin{equation}
    \widetilde\rho+\widetilde p_r
    =
    \widetilde\rho+\widetilde p_\phi
    =0,
    \qquad
    \widetilde\rho+\widetilde p_z
    =
    2\rho_F>0 .
\label{eq:NECeffcyl}
\end{equation}
The cylindrical NEC pattern is therefore identical to that of the
original fractonic source.

For the spherical fracton-derived source,
\begin{equation}
    T^\mu{}_\nu
    =
    \rho_F
    \operatorname{diag}
    \left(
       -1,-\frac53,\frac13,\frac13
    \right),
    \qquad
    \rho_F=\frac{S_F}{r^6},
\label{eq:sphsource-repeat}
\end{equation}
the same transformation gives
\begin{align}
    \widetilde T^t{}_t
    &=
    \frac{\lambda}{1-2\lambda}\rho_F,
    \label{eq:Teffsphtt}
    \\
    \widetilde T^r{}_r
    &=
    \frac{7\lambda-2}{3(1-2\lambda)}\rho_F,
    \label{eq:Teffsphrr}
    \\
    \widetilde T^\theta{}_\theta
    =
    \widetilde T^\phi{}_\phi
    &=
    \frac{4-5\lambda}{3(1-2\lambda)}\rho_F .
\label{eq:Teffsphang}
\end{align}
Equivalently,
\begin{align}
    \widetilde\rho
    &=
    \frac{\lambda}{2\lambda-1}\rho_F,
    \label{eq:rhoeffsph}
    \\
    \widetilde p_r
    &=
    -\frac{7\lambda-2}{3(2\lambda-1)}\rho_F,
    \label{eq:preffsph}
    \\
    \widetilde p_t
    &=
    -\frac{4-5\lambda}{3(2\lambda-1)}\rho_F,
\label{eq:pteffsph}
\end{align}
where
$\widetilde p_t=\widetilde p_\theta=\widetilde p_\phi$.
Their null combinations reduce to
\begin{equation}
    \widetilde\rho+\widetilde p_r
    =
    -\frac23\rho_F<0,
\label{eq:NECeffsphrad}
\end{equation}
and
\begin{equation}
    \widetilde\rho+\widetilde p_t
    =
    \frac43\rho_F>0,
\label{eq:NECeffsphtan}
\end{equation}
independently of $\lambda$, as required by
Eq.~\eqref{eq:NECinvariance}. The radial NEC violation relevant to the
wormhole sector is therefore a property of the original fractonic stress
pattern.

The effective transformation also leaves unchanged the coordinate powers
carried by the two sources: the cylindrical tensor is proportional to
$r^{-4}$ and the spherical tensor to $r^{-6}$ in the radial coordinate
used to define the embedding. In the spherical geometries the physical radial dependence follows from the areal radius $R=h(r)$ on each branch.

The independent metric equations constrain the coupling $\lambda$. In the cylindrical sector this requirement
selects two discrete values of the Rastall parameter. The spherical sector
has a richer branch structure: it contains a general-relativistic
wormhole, a continuous Rastall family without a throat, and a degenerate
Rastall branch in which the field equations select $\lambda=7/8$ and an
additional integration constant generates a regular throat. We first turn
to the cylindrical geometry.

\section{Exact cylindrical solutions}
\label{sec:solution}

We now turn to the gravitational geometry generated by the cylindrical
fracton-derived source. Static cylindrically symmetric spacetimes have been
extensively studied in general relativity and modified gravity
\cite{BronnikovSantosWang2020,ShamirYaqootMustafa2021,MalikEtAl2023}.
Here the matter sector is fixed by Eq.~\eqref{eq:Tfinalfracton}, and the
corresponding effective Rastall source is given by
Eqs.~\eqref{eq:rhoeffcyl}--\eqref{eq:pzeffcyl}.

We consider the general static cylindrical line element
\begin{equation}
    ds^2
    =
    -F(r)\,dt^2
    +\frac{dr^2}{G(r)}
    +r^2d\phi^2
    +K(r)\,dz^2 ,
\label{eq:cylmetric}
\end{equation}
where the radial coordinate has been chosen so that
$g_{\phi\phi}=r^2$. The functions $F$, $G$, and $K$ are initially
independent.

The conservation equation for the effective source,
$\nabla_\mu\widetilde T^\mu{}_\nu=0$, contains only one independent
nontrivial component. For an anisotropic cylindrical source it reads
\begin{equation}
    \widetilde p_r'
    +
    \frac{F'}{2F}
    \left(
        \widetilde\rho+\widetilde p_r
    \right)
    +
    \frac{1}{r}
    \left(
        \widetilde p_r-\widetilde p_\phi
    \right)
    +
    \frac{K'}{2K}
    \left(
        \widetilde p_r-\widetilde p_z
    \right)
    =0 .
\label{eq:cylconservation}
\end{equation}
For the effective fractonic source,
\begin{equation}
    \widetilde p_r
    =
    \widetilde p_\phi
    =
    -\widetilde\rho ,
\end{equation}
so the terms involving $F'/F$ and the transverse anisotropy vanish.
Using $\rho_F=C_F/r^4$ together with
Eqs.~\eqref{eq:rhoeffcyl}--\eqref{eq:pzeffcyl}, the remaining equation
gives
\begin{equation}
    \frac{K'}{K}
    =
    \frac{q}{r},
\label{eq:Kfirst}
\end{equation}
where
\begin{equation}
    q
    =
    \frac{4\lambda}{2\lambda-1}.
\label{eq:qLambda}
\end{equation}
Hence
\begin{equation}
    K(r)
    =
    K_0 r^q ,
    \qquad K_0>0 .
\label{eq:Ksolution}
\end{equation}

The longitudinal power law is therefore not imposed as an additional
metric ansatz. It follows from conservation of the effective source, and
its exponent is tied directly to the Rastall parameter. At this stage
$q$ remains unrestricted apart from the relation
\eqref{eq:qLambda}; its allowed values will be determined only after the
remaining gravitational equations are imposed.

With Eq.~\eqref{eq:Ksolution}, the $tt$ and $rr$ components of the
Einstein tensor take the form
\begin{align}
    G^t{}_t
    &=
    \frac{
        q^2G+(q+2)rG'
    }{4r^2},
\label{eq:Gttcyl}
    \\
    G^r{}_r
    &=
    \frac{
        G\left[(q+2)rF'+2qF\right]
    }{4r^2F}.
\label{eq:Grrcyl}
\end{align}
Since the effective source satisfies
$\widetilde T^t{}_t=\widetilde T^r{}_r$, their difference must vanish.
Equations~\eqref{eq:Gttcyl} and~\eqref{eq:Grrcyl} then give
\begin{equation}
    \frac{F'}{F}
    =
    \frac{G'}{G}
    +
    \frac{q(q-2)}{q+2}\frac{1}{r},
\label{eq:FGdifferential}
\end{equation}
which integrates to
\begin{equation}
    F(r)
    =
    F_0
    r^{q(q-2)/(q+2)}
    G(r),
    \qquad F_0>0 .
\label{eq:Fgeneral}
\end{equation}
This relation is valid before the full compatibility condition has been
used. In particular, the exponent relating $F$ and $G$ cannot yet be
replaced by its final value.

The $tt$ equation,
\begin{equation}
    G^t{}_t
    =
    -\frac{\lambda}{2\lambda-1}
    \frac{C_F}{r^4},
\end{equation}
can be simplified by using Eq.~\eqref{eq:qLambda},
\begin{equation}
    \frac{\lambda}{2\lambda-1}
    =
    \frac{q}{4}.
\end{equation}
It follows that
\begin{equation}
    (q+2)rG'+q^2G
    =
    -\frac{qC_F}{r^2}.
\label{eq:Gequation-general}
\end{equation}
The exceptional cases can be checked before integration. At $q=-2$, equality of the temporal and radial Einstein components forces $G=0$. For $q\ne-2$, using the radial equation in the difference $G^z{}_z-G^\phi{}_\phi$ gives $q(q-2)C_F/[2(q+2)r^4]$. The source requires $2C_F/r^4$, excluding both resonant roots $q=1\pm\sqrt5$ as well as $q=0$. The value $q=2$ is inaccessible for finite $\lambda$.

For the nondegenerate values relevant below, its solution is
\begin{equation}
    G(r)
    =
    \mu r^{-q^2/(q+2)}
    -
    \frac{qC_F}{q^2-2q-4}\,
    \frac{1}{r^2},
\label{eq:Ggeneral}
\end{equation}
where $\mu$ is an integration constant.

Equations~\eqref{eq:Ksolution}, \eqref{eq:Fgeneral}, and
\eqref{eq:Ggeneral} satisfy the conservation law and the $tt$ and $rr$
field equations, but the angular and longitudinal equations remain to be
imposed. Their compatibility is restrictive. Substitution of the above
functions into either remaining independent equation gives
\begin{equation}
    q^2-6q-8=0 .
\label{eq:qconstraint}
\end{equation}
The complete gravitational system therefore allows only
\begin{equation}
    q_\pm
    =
    3\pm\sqrt{17}.
\label{eq:qpm}
\end{equation}
Using Eq.~\eqref{eq:qLambda}, the corresponding Rastall parameters are
\begin{equation}
    \lambda_\pm
    =
    \frac{7\pm\sqrt{17}}{16}.
\label{eq:lambdapm}
\end{equation}

The same compatibility condition also simplifies the metric functions.
From Eq.~\eqref{eq:qconstraint},
\begin{equation}
    q(q-2)=4(q+2),
\end{equation}
so that Eq.~\eqref{eq:Fgeneral} reduces only at this stage to
\begin{equation}
    F(r)
    =
    F_0 r^4 G(r).
\label{eq:Fsolution}
\end{equation}
Likewise,
\begin{equation}
    \frac{q^2}{q+2}
    =
    \frac{q+4}{2},
\end{equation}
and
\begin{equation}
    q^2-2q-4=4(q+1).
\end{equation}
It is therefore convenient to define
\begin{equation}
    a
    =
    \frac{q+4}{2},
\label{eq:adef}
\end{equation}
and
\begin{equation}
    D_F
    =
    \frac{C_F}{4}\,
    \frac{q}{q+1}.
\label{eq:DF}
\end{equation}
The radial metric function then assumes the compact form
\begin{equation}
    G(r)
    =
    \mu r^{-a}
    -
    \frac{D_F}{r^2}.
\label{eq:Gsolution}
\end{equation}

The order of this derivation is important. The relation
$F=F_0r^4G$ is not an independent assumption and does not follow from
$\widetilde T^t{}_t=\widetilde T^r{}_r$ alone. It emerges only after the
remaining field equations impose Eq.~\eqref{eq:qconstraint}. Thus the
same compatibility condition simultaneously selects the allowed
longitudinal exponents, fixes the Rastall parameters, and determines the
relative radial scaling of the temporal and radial metric functions.

The discrete selection in Eq.~\eqref{eq:lambdapm} is a characteristic
feature of the cylindrical construction. The Rastall parameter has not
been chosen to obtain a desired causal geometry: the fracton-derived
stress tensor, its effective conservation law, and the independent
gravitational equations together admit only these two values within the
present ansatz. In particular, the general-relativistic value
$\lambda=1$ does not satisfy Eq.~\eqref{eq:qconstraint}
and therefore does not belong to this cylindrical family.

The two allowed roots produce different radial geometries. For the lower
branch,
\begin{equation}
    q_-
    =
    3-\sqrt{17}<0,
\end{equation}
and
\begin{equation}
    a_-
    =
    \frac{7-\sqrt{17}}{2},
    \qquad
    0<a_-<2 .
\label{eq:aminus}
\end{equation}
The metric functions become
\begin{align}
    K_-(r)
    &=
    K_0 r^{3-\sqrt{17}},
\label{eq:Kminus}
    \\
    G_-(r)
    &=
    \mu r^{-a_-}
    -
    \frac{D_F}{r^2},
\label{eq:Gminus}
    \\
    F_-(r)
    &=
    F_0 r^4 G_-(r).
\label{eq:Fminus}
\end{align}
For this branch,
\begin{equation}
    \frac{q_-}{q_-+1}>0,
\end{equation}
and hence $D_F>0$ for $C_F>0$. If $\mu>0$, the two terms in
Eq.~\eqref{eq:Gminus} balance at
\begin{equation}
    r_h
    =
    \left(
        \frac{D_F}{\mu}
    \right)^{1/(2-a_-)} .
\label{eq:rhminus}
\end{equation}
Since $a_-<2$,
\begin{equation}
    G_-(r)>0
    \qquad
    \text{for}
    \qquad
    r>r_h ,
\end{equation}
whereas $G_-(r)<0$ for $r<r_h$. Because
$F_-=F_0r^4G_-$, the two metric functions share the same zero. The lower
branch therefore has a static exterior and a nonstatic interior separated
by the surface $r=r_h$.

This structure suggests a black-string interpretation. Cylindrical black
objects are familiar in general relativity, most notably in the
asymptotically anti-de Sitter solutions of
Refs.~\cite{Lemos1995,LemosZanchin1996}. The present geometry has a
different asymptotic structure. At this stage, however, the common zero
of $F_-$ and $G_-$ identifies only a candidate horizon. Its regularity and
causal character will be established independently in
Sec.~\ref{sec:horizon}.

For the upper branch,
\begin{equation}
    q_+
    =
    3+\sqrt{17}>0,
\end{equation}
and
\begin{equation}
    a_+
    =
    \frac{7+\sqrt{17}}{2}>2 .
\label{eq:aplus}
\end{equation}
The corresponding functions are
\begin{align}
    K_+(r)
    &=
    K_0 r^{3+\sqrt{17}},
\\
    G_+(r)
    &=
    \mu r^{-a_+}
    -
    \frac{D_F}{r^2},
\\
    F_+(r)
    &=
    F_0 r^4 G_+(r).
\end{align}
For $\mu>0$ they again admit a finite zero. For either root, $\mu\leq0$ gives $G<0$ at every positive radius and hence no static region. Since $a_+>2$, however, the causal arrangement is
reversed: the region at smaller $r$ is static, whereas the geometry
becomes nonstatic beyond the zero of $G_+$. The corresponding surface is
therefore of cosmological type. Since the region
near $r=0$ is static, with $G_+(r)>0$, the constant-$r$ hypersurfaces are
timelike there. The curvature singularity at the axis is consequently a
timelike singularity lying in the static region, with no intervening
horizon shielding it from that region. The upper branch therefore contains
a naked timelike singularity, in contrast with the horizon-shielded
spacelike singularity of the lower branch. The two values of the Rastall
parameter thus distinguish not only algebraic solutions but also different
causal branches of the cylindrical system.

The source amplitude controls the characteristic radial scale without
affecting this discrete branch selection. Since
\begin{equation}
    D_F\propto C_F,
\end{equation}
Eq.~\eqref{eq:rhminus} shows that, for fixed $\mu$, increasing $C_F$
moves the lower-branch candidate horizon outward. The analogous scale in
the upper branch responds differently because the ordering of the two
radial powers is reversed when $a_+>2$.

Before turning to the causal analysis, it is useful to summarize the
matter support of these solutions. The original cylindrical
fracton-derived tensor has positive energy density and satisfies
\begin{equation}
    \rho_F=|p_r|=|p_\phi|=|p_z|.
\end{equation}
Its WEC and DEC are therefore satisfied. Moreover,
\begin{equation}
    \rho_F+p_r+p_\phi+p_z=0,
\end{equation}
so that the corresponding strong-energy-condition trace combination is
saturated. The original source is consequently nonexotic in the usual
pointwise energy-condition sense.

For the effective Rastall tensor, the NEC requires no separate
branch-by-branch calculation. Equation~\eqref{eq:NECinvariance} implies
directly that
\begin{equation}
    \widetilde\rho+\widetilde p_r
    =
    \widetilde\rho+\widetilde p_\phi
    =0 ,
\label{eq:effNECtrans}
\end{equation}
and
\begin{equation}
    \widetilde\rho+\widetilde p_z
    =
    2\rho_F>0 .
\label{eq:effNEClong}
\end{equation}
Thus both effective branches inherit exactly the same NEC pattern as the
original fractonic source.

The remaining energy conditions do distinguish the two branches. For the
lower one,
\begin{equation}
    \frac{\widetilde\rho_-}{\rho_F}
    =
    \frac{3-\sqrt{17}}{4}<0,
\end{equation}
so the WEC and DEC are violated, while the strong-energy-condition trace
combination is positive. For the upper branch,
\begin{equation}
    \frac{\widetilde\rho_+}{\rho_F}
    =
    \frac{3+\sqrt{17}}{4}>0,
\end{equation}
whereas the corresponding strong-energy-condition trace combination is
negative. The NEC is therefore common to both effective branches, as it
must be from Eq.~\eqref{eq:NECinvariance}, while the other pointwise
energy conditions depend on the selected Rastall branch.

At a fixed value of the coordinate $r$, the magnitude of the effective
source scales linearly with $C_F$, since $\rho_F=C_F/r^4$. This is
different from comparing the source at a fixed position relative to the
moving horizon. Using Eq.~\eqref{eq:rhminus}, one finds
\begin{equation}
    \left|
    \widetilde T^\mu{}_\nu
    \right|_{r/r_h=\mathrm{const.}}
    \propto
    C_F^{-(2+\sqrt{17})}.
\label{eq:CFscaling}
\end{equation}
Thus increasing the fractonic amplitude moves the lower-branch horizon
outward while decreasing the local magnitude of the effective source
evaluated at a fixed value of $r/r_h$. The two scalings refer to different
comparisons and are therefore consistent.

\begin{figure*}[t]
    \centering
    \includegraphics[width=0.92\textwidth]
    {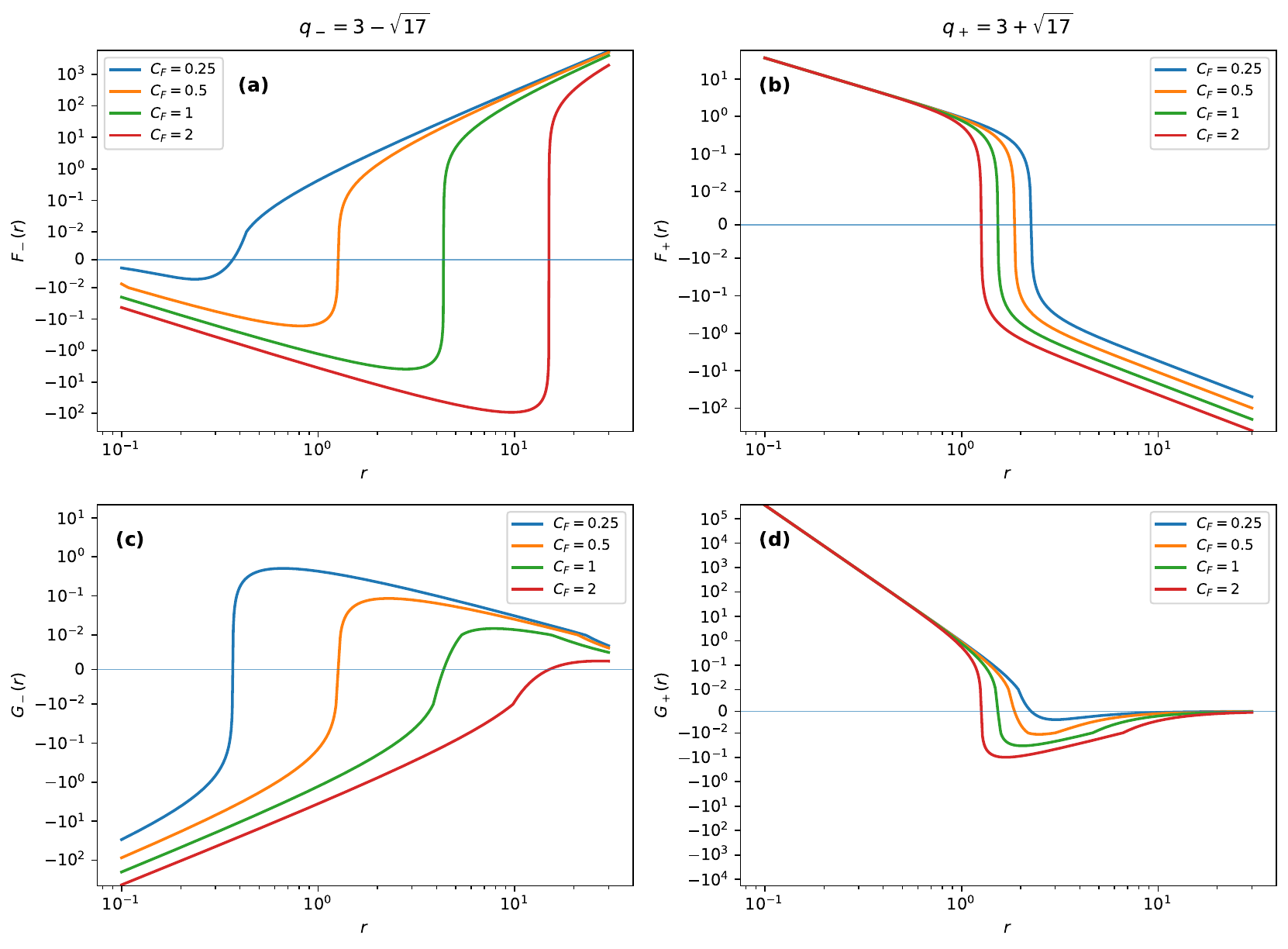}
    \caption{
    Metric functions for the two cylindrical branches
    $q_\pm=3\pm\sqrt{17}$, with $\mu=F_0=1$, for representative
    fractonic amplitudes $C_F=0.25,\,0.5,\,1,$ and $2$.
    The radial axis is logarithmic and the ordinates use a symmetric logarithmic scale with a linear region around zero. Panels (a) and (c) show $F_-(r)$ and $G_-(r)$ for the lower branch,
    while panels (b) and (d) show $F_+(r)$ and $G_+(r)$ for the upper
    branch. In each case the two metric functions have a common zero.
    For the lower branch, increasing $C_F$ shifts this zero toward larger
    radii, whereas for the upper branch the shift occurs toward smaller
    radii. The opposite behavior reflects the different signs of
    $2-a_\pm$ and accompanies the distinct causal interpretation of the
    two branches: a black-string horizon with a static exterior for
    $q_-$ and a cosmological-type horizon bounding a static inner region
    for $q_+$.
    }
    \label{fig:cylindrical-branches}
\end{figure*}

The contrasting behavior of the two cylindrical branches is illustrated
in Fig.~\ref{fig:cylindrical-branches}, where the metric functions
$F_\pm(r)$ and $G_\pm(r)$ are shown for representative values of the
fractonic amplitude $C_F$. We set $\mu=F_0=1$ only for the purpose of
displaying the radial dependence. In each branch, $F_\pm$ and $G_\pm$
vanish at the same radius, as follows directly from
$F=F_0r^4G$ after the branch condition has been imposed. The figure also
makes visible the opposite response of the two branches to the fractonic
amplitude: increasing $C_F$ moves the common zero toward larger radii for
$q_-$, whereas it moves it toward smaller radii for $q_+$. This behavior
is consistent with the different signs of $2-a_\pm$ in the corresponding
horizon relation and provides a direct graphical representation of the
distinct causal structures discussed above.

The remainder of the cylindrical analysis will focus primarily on the
lower branch, which possesses the static exterior required for a
black-string interpretation. We first establish that $r=r_h$ is a regular
nonextremal Killing horizon and determine its causal extension. We then
analyze the curvature and the large-radius geometry. As will be shown,
the latter approaches a vacuum Kasner--Levi-Civita regime. The Kasner
relations are already satisfied by the homogeneous large-radius sector,
while the compatibility condition \eqref{eq:qconstraint} selects the
particular members of this vacuum family realized by the complete
fracton-sourced solutions.

\section{Horizon and causal structure}
\label{sec:horizon}

We now examine the causal structure of the lower cylindrical branch. As
shown in Sec.~\ref{sec:solution}, for $\mu>0$ the functions $F(r)$ and
$G(r)$ vanish simultaneously at
\begin{equation}
    r_h
    =
    \left(
        \frac{D_F}{\mu}
    \right)^{1/(2-a_-)},
\label{eq:rh}
\end{equation}
with $0<a_-<2$. The region $r>r_h$ is static, whereas the signs of
$F$ and $G$ are reversed for $r<r_h$. We now show that the surface
$r=r_h$ is a regular nonextremal Killing horizon.

Using
\begin{equation}
    G(r)
    =
    \mu r^{-a_-}
    -
    \frac{D_F}{r^2}
\label{eq:Ghorizon}
\end{equation}
together with $G(r_h)=0$, its derivative at the zero is
\begin{equation}
    G'(r_h)
    =
    (2-a_-)\frac{D_F}{r_h^3}.
\label{eq:Gprimeh}
\end{equation}
Since $D_F>0$ and $a_-<2$,
\begin{equation}
    G'(r_h)>0 .
\end{equation}
The zero is therefore simple. Near the horizon,
\begin{equation}
    G(r)
    \simeq
    G'(r_h)(r-r_h),
\label{eq:Gnearh}
\end{equation}
and, because $F=F_0r^4G$,
\begin{equation}
    F(r)
    \simeq
    F_0 r_h^4 G'(r_h)(r-r_h).
\label{eq:Fnearh}
\end{equation}
Both metric functions thus vanish linearly at the same radial position.

To determine whether the apparent divergence of $g_{rr}=1/G$ is removable,
we introduce an ingoing null coordinate. Radial null curves satisfy
\begin{equation}
    -F(r)\,dt^2+\frac{dr^2}{G(r)}=0 ,
\end{equation}
which motivates the tortoise coordinate
\begin{equation}
    \frac{dr_*}{dr}
    =
    \frac{1}{\sqrt{F(r)G(r)}}
    =
    \frac{1}{\sqrt{F_0}\,r^2G(r)} .
\label{eq:tortoise}
\end{equation}
Here the square root is evaluated in the static exterior. The final, signed expression defines the continuation used in the advanced coordinate across the horizon.
Defining
\begin{equation}
    v=t+r_* ,
\label{eq:advancedtime}
\end{equation}
the metric becomes
\begin{equation}
    ds^2
    =
    -F_0r^4G(r)\,dv^2
    +2\sqrt{F_0}\,r^2\,dv\,dr
    +r^2d\phi^2
    +K_0r^{q_-}dz^2 .
\label{eq:EFmetric}
\end{equation}
All coefficients in Eq.~\eqref{eq:EFmetric} remain finite at $r=r_h$.
In particular, the $dv\,dr$ coefficient is finite and nonzero there.
The divergence of $g_{rr}$ in the original static coordinates is therefore
a coordinate effect, and the geometry admits a smooth local continuation
across the surface.

The same surface can be characterized geometrically. A hypersurface
$r=\mathrm{const.}$ has normal
\begin{equation}
    n_\mu=\partial_\mu r ,
\end{equation}
whose squared norm is
\begin{equation}
    n_\mu n^\mu=g^{rr}=G(r).
\end{equation}
At $r=r_h$,
\begin{equation}
    n_\mu n^\mu\big|_{r_h}=0 ,
\end{equation}
so the hypersurface is null. Moreover, the static Killing vector
\begin{equation}
    \xi^\mu=(\partial_t)^\mu
\end{equation}
has norm
\begin{equation}
    \xi^\mu\xi_\mu
    =
    g_{tt}
    =
    -F(r),
\end{equation}
which also vanishes at $r_h$. The null surface is therefore a Killing
horizon generated by $\partial_t$
\cite{Wald1984,Poisson2004}.

Its nonextremal character can be seen directly from the surface gravity.
For the normalization of the Killing vector implied by the time
coordinate in Eq.~\eqref{eq:cylmetric}, one may write
\begin{equation}
    \kappa_h
    =
    \frac12
    \sqrt{\frac{G}{F}}\,
    F'
    \bigg|_{r=r_h}.
\label{eq:kappadef}
\end{equation}
Using $F=F_0r^4G$ and $G(r_h)=0$, this becomes
\begin{equation}
    \kappa_h
    =
    \frac{\sqrt{F_0}}{2}\,
    r_h^2G'(r_h),
\end{equation}
or, from Eq.~\eqref{eq:Gprimeh},
\begin{equation}
    \kappa_h
    =
    \frac{\sqrt{F_0}}{2}
    (2-a_-)\frac{D_F}{r_h}.
\label{eq:kappah}
\end{equation}
Thus
\begin{equation}
    \kappa_h>0 ,
\end{equation}
and the horizon is nonextremal.

The numerical normalization of $\kappa_h$ deserves one qualification.
The exterior is not asymptotically flat, and, as shown in
Sec.~\ref{sec:kasner}, its large-radius limit is of
Kasner--Levi-Civita type. There is therefore no canonical asymptotic
normalization of the Killing vector $\partial_t$ analogous to the usual
choice in an asymptotically flat spacetime. A constant rescaling of the
time coordinate rescales $\xi^\mu$ and hence $\kappa_h$. The invariant
statement needed here is that the horizon is simple and has nonzero
surface gravity for any finite nonzero normalization of the Killing
generator. We shall therefore use Eq.~\eqref{eq:kappah} only as a
diagnostic of nonextremality, without assigning an invariant
thermodynamic temperature to this normalization.

The same conclusion is reflected in the near-horizon behavior of the
tortoise coordinate. From Eqs.~\eqref{eq:tortoise} and
\eqref{eq:Gnearh},
\begin{equation}
    r_*
    \simeq
    \frac{1}{\sqrt{F_0}\,r_h^2G'(r_h)}
    \ln|r-r_h|
    =
    \frac{1}{2\kappa_h}
    \ln|r-r_h| .
\label{eq:tortoisenear}
\end{equation}
This is the logarithmic behavior associated with a simple nonextremal
Killing horizon and permits a local Kruskal-type extension
\cite{Poisson2004}. Introducing the retarded coordinate
\begin{equation}
    u=t-r_* ,
\end{equation}
one may define locally
\begin{equation}
    U=-e^{-\kappa_h u},
    \qquad
    V=e^{\kappa_h v},
\label{eq:Kruskalcoords}
\end{equation}
for which the coordinate singularity at $r=r_h$ is removed.

The orientation of radial null propagation further displays the causal
change across the horizon. Setting $d\phi=dz=0$ in
Eq.~\eqref{eq:EFmetric}, the nontrivial radial null family satisfies
\begin{equation}
    \frac{dr}{dv}
    =
    \frac{\sqrt{F_0}}{2}\,r^2G(r).
\label{eq:nullrays}
\end{equation}
Consequently,
\begin{equation}
    \frac{dr}{dv}>0
    \quad (r>r_h),
    \qquad
    \frac{dr}{dv}=0
    \quad (r=r_h),
    \qquad
    \frac{dr}{dv}<0
    \quad (r<r_h).
\label{eq:nullsigns}
\end{equation}
Outgoing radial null curves can move toward larger $r$ in the static
exterior, become tangent to the horizon at $r_h$, and evolve toward
decreasing $r$ after crossing into the interior. Together with the
regular Eddington--Finkelstein extension and the simple zero of the metric
functions, this establishes the causal character expected of the horizon
of the lower cylindrical branch.

Inside the horizon, $F<0$ and $G<0$. The coordinates $t$ and $r$
therefore exchange their causal roles: $r$ becomes timelike while $t$
becomes spacelike. As a consequence, the curvature singularity reached at
$r=0$ is a spacelike curvature singularity in the black-string
interior. Its presence and the regularity of the curvature at $r=r_h$
will be verified directly from curvature invariants in the next section.

The lower branch can thus be identified as a static black-string geometry
with a regular nonextremal cylindrical Killing horizon and a spacelike
curvature singularity in its interior. Its exterior also differs
substantially from the asymptotically AdS black strings of
Refs.~\cite{Lemos1995,LemosZanchin1996}. Although the fractonic source
decays with increasing $r$, the spacetime approaches an anisotropic
Ricci-flat Kasner--Levi-Civita vacuum.

\section{Curvature and Kasner--Levi-Civita asymptotics}
\label{sec:kasner}

The causal analysis of Sec.~\ref{sec:horizon} established that the common
zero of $F(r)$ and $G(r)$ is a regular nonextremal Killing horizon. We now
examine the curvature of the lower branch and determine the geometry
approached at large radius. Throughout this section,
\begin{equation}
    G(r)
    =
    \mu r^{-a_-}
    -
    \frac{D_F}{r^2},
\label{eq:Gcurvature}
\end{equation}
with
\begin{equation}
    a_-=\frac{7-\sqrt{17}}{2},
    \qquad
    q_-=3-\sqrt{17},
\label{eq:aminusqminus}
\end{equation}
so that $0<a_-<2$ and $q_-<0$.

The Ricci scalar and the quadratic Ricci invariant have the radial
behavior
\begin{equation}
    R
    =
    \frac{\mathcal R_0}{r^4},
\label{eq:RicciScalarCyl}
\end{equation}
and
\begin{equation}
    R_{\mu\nu}R^{\mu\nu}
    =
    \frac{\mathcal R_2}{r^8},
\label{eq:RicciSquaredCyl}
\end{equation}
where $\mathcal R_0$ and $\mathcal R_2$ are finite constants determined
by the fractonic amplitude and the selected Rastall branch. Since the
horizon occurs at the finite nonzero radius $r_h$, both quantities remain
finite there. This is consistent with the regular extension across
$r=r_h$ constructed in Sec.~\ref{sec:horizon}; in particular, neither
Ricci invariant develops a singularity at the Killing horizon.

The behavior at $r=0$ is qualitatively different. Equations
\eqref{eq:RicciScalarCyl} and \eqref{eq:RicciSquaredCyl} diverge as
$r\rightarrow0$, so this surface is a genuine curvature singularity. As
discussed in Sec.~\ref{sec:horizon}, $r$ becomes timelike after crossing
the lower-branch horizon. The singularity at $r=0$ is therefore not
causally a static singular axis, even though $r$ originated as the
cylindrical radial coordinate in the exterior. It is a spacelike
curvature singularity lying in the black-string interior.

At large radius,
\begin{equation}
    R\longrightarrow0,
    \qquad
    R_{\mu\nu}R^{\mu\nu}\longrightarrow0,
\end{equation}
while the fracton-derived source decays as
\begin{equation}
    \rho_F
    =
    \frac{C_F}{r^4}
    \longrightarrow0 .
\end{equation}
The effective Rastall source vanishes in the same limit. The field
equations therefore approach their vacuum form. This does not require
the metric to become asymptotically Minkowskian: the anisotropic radial
scaling of the cylindrical geometry can survive after the matter terms
have become negligible.

This conclusion can be sharpened by comparing the asymptotic decay rates
of the Ricci and Weyl sectors. The Ricci curvature inherited from the
fractonic source decays as $r^{-4}$, whereas the orthonormal Weyl
components of the asymptotic radial Kasner geometry behave as
$x^{-2}\sim r^{-(2+a_-)}$. Since $2+a_-\simeq3.44<4$, the Weyl curvature
decays more slowly than the Ricci contribution. Accordingly, the leading
large-radius curvature is vacuum dominated, with the Kretschmann scalar
asymptotically controlled by the Weyl sector. This provides a direct curvature criterion for the approach
to the Kasner--Levi-Civita vacuum.

Since $a_-<2$, the first term in Eq.~\eqref{eq:Gcurvature} dominates
asymptotically,
\begin{equation}
    G(r)
    \simeq
    \mu r^{-a_-}.
\label{eq:Gasymptotic}
\end{equation}
Together with
\begin{equation}
    F(r)=F_0r^4G(r),
    \qquad
    K(r)=K_0r^{q_-},
\end{equation}
this gives
\begin{equation}
    F(r)
    \simeq
    F_0\mu r^{4-a_-},
    \qquad
    K(r)
    \simeq
    K_0r^{q_-}.
\label{eq:FKasymptotic}
\end{equation}
The asymptotic metric is therefore
\begin{equation}
    ds^2
    \simeq
    -F_0\mu r^{4-a_-}dt^2
    +
    \frac{r^{a_-}}{\mu}\,dr^2
    +
    r^2d\phi^2
    +
    K_0r^{q_-}dz^2 .
\label{eq:asymptoticmetricr}
\end{equation}

Its geometrical character becomes more transparent after introducing the
proper radial coordinate $x$ through
\begin{equation}
    dx
    =
    \frac{dr}{\sqrt{G(r)}}.
\label{eq:properradialdef}
\end{equation}
Using Eq.~\eqref{eq:Gasymptotic},
\begin{equation}
    dx
    \simeq
    \frac{1}{\sqrt{\mu}}\,
    r^{a_-/2}dr,
\end{equation}
which gives
\begin{equation}
    x
    \simeq
    \frac{2}
    {(2+a_-)\sqrt{\mu}}\,
    r^{(2+a_-)/2},
\label{eq:xofr}
\end{equation}
up to an additive constant. Hence
\begin{equation}
    r
    \propto
    x^{2/(2+a_-)} .
\label{eq:rofx}
\end{equation}

After constant rescalings of $t$, $\phi$, and $z$, the leading
large-radius metric takes the radial Kasner form
\begin{equation}
    ds^2
    \simeq
    -x^{2p_t}d\bar t^2
    +dx^2
    +x^{2p_\phi}d\bar\phi^2
    +x^{2p_z}d\bar z^2 ,
\label{eq:radialKasner}
\end{equation}
with
\begin{align}
    p_t
    &=
    \frac{4-a_-}{2+a_-},
\label{eq:ptKasner}
    \\
    p_\phi
    &=
    \frac{2}{2+a_-},
\label{eq:pphiKasner}
    \\
    p_z
    &=
    \frac{q_-}{2+a_-}.
\label{eq:pzKasner}
\end{align}

For the lower branch these exponents are
\begin{align}
    p_t
    &=
    \frac{7+3\sqrt{17}}{26},
\label{eq:ptExact}
    \\
    p_\phi
    &=
    \frac{11+\sqrt{17}}{26},
\label{eq:pphiExact}
    \\
    p_z
    &=
    \frac{4-2\sqrt{17}}{13}.
\label{eq:pzExact}
\end{align}
Numerically,
\begin{equation}
    (p_t,p_\phi,p_z)
    \simeq
    (0.74497,\,0.58166,\,-0.32663).
\label{eq:KasnerNumerical}
\end{equation}
They satisfy exactly
\begin{equation}
    p_t+p_\phi+p_z=1,
    \qquad
    p_t^2+p_\phi^2+p_z^2=1,
\label{eq:KasnerRelations}
\end{equation}
the standard vacuum Kasner relations
\cite{Kasner1921}.

It is useful to clarify the origin of this result. The Kasner relations
are not an additional consequence of the discrete compatibility
condition \eqref{eq:qconstraint}. Before imposing that condition, the
homogeneous large-radius solution of the equations derived in
Sec.~\ref{sec:solution} has
\begin{equation}
    G(r)\sim r^{-b},
    \qquad
    b=\frac{q^2}{q+2},
\label{eq:generalbasym}
\end{equation}
and
\begin{equation}
    F(r)\sim r^{-2q/(q+2)},
    \qquad
    K(r)\sim r^q .
\label{eq:generalFKasym}
\end{equation}
Passing to the corresponding proper radial coordinate gives
\begin{equation}
    p_t
    =
    \frac{-2q/(q+2)}{2+b},
    \qquad
    p_\phi
    =
    \frac{2}{2+b},
    \qquad
    p_z
    =
    \frac{q}{2+b}.
\label{eq:generalKasnerexponents}
\end{equation}
Direct substitution shows that these exponents already satisfy both
relations in Eq.~\eqref{eq:KasnerRelations}. The full compatibility condition selects the discrete values of $q$, and
hence the particular Kasner--Levi-Civita members realized by the complete
fracton-sourced solutions.

In Eq.~\eqref{eq:radialKasner}, $x$ is the proper distance in the spacelike radial direction of a static cylindrical geometry. The appropriate interpretation is the radial Kasner representation of a
Levi--Civita vacuum geometry, the general static cylindrically symmetric
vacuum spacetime
\cite{LeviCivita1919,BronnikovSantosWang2020,RacskoGergely2023}.
The complete metric at finite $r$ is not Levi--Civita, since the
fracton-derived source remains present there; the identification applies
to the asymptotic vacuum regime.

The negative longitudinal exponent is a distinctive feature of the
selected lower branch. Since
\begin{equation}
    p_z<0,
\end{equation}
one has
\begin{equation}
    g_{zz}
    \sim
    x^{2p_z}
    \longrightarrow0
    \qquad
    (x\rightarrow\infty).
\label{eq:gzzasymptotic}
\end{equation}
This behavior is part of the anisotropic radial scaling of the
Kasner--Levi-Civita vacuum and does not by itself represent a curvature
singularity. The temporal and azimuthal metric components grow with
positive powers of $x$, whereas the longitudinal component decreases.
The resulting geometry is therefore highly anisotropic even after the
matter source has become negligible.

The asymptotic structure also distinguishes the present solution from
the standard four-dimensional black strings supported by a negative
cosmological constant. The Lemos black strings are asymptotically
anti-de Sitter
\cite{Lemos1995,LemosZanchin1996}, whereas no cosmological constant is
introduced here. The fractonic source decays at large radius and the
metric approaches a member of the Ricci-flat Kasner--Levi-Civita family.

The lower cylindrical branch is thus characterized by a regular
nonextremal Killing horizon separating a static exterior from a
nonstatic interior containing a spacelike curvature singularity at
$r=0$. At large radius, the matter source becomes negligible and the
exterior approaches a radial Kasner--Levi-Civita vacuum with a contracting
longitudinal metric component. This completes the cylindrical analysis.
We now turn to the spherical fracton-derived source, whose pressure
anisotropy and different relation between the embedding coordinate and
the physical areal radius lead to a qualitatively different branch
structure.

\section{Spherical sector and wormhole branches}
\label{sec:wormhole}

We now turn to the spherical fracton-derived source obtained in
Sec.~\ref{sec:fracton}. In the radial coordinate inherited from the
flat-space construction, its energy density and principal pressures are
\begin{equation}
    \rho_F=\frac{S_F}{r^6},
    \qquad
    p_r=-\frac{5}{3}\rho_F,
    \qquad
    p_t=\frac{1}{3}\rho_F ,
\label{eq:spherical-source-VII}
\end{equation}
where $p_t=p_\theta=p_\phi$. In particular,
\begin{equation}
    \rho_F+p_r=-\frac{2}{3}\rho_F<0 ,
\end{equation}
so the radial NEC violation is already part of the fracton-derived
stress pattern. As shown in Sec.~\ref{sec:rastall}, this null contraction
is unchanged by the Rastall trace redefinition.

We consider the static spherically symmetric line element
\begin{equation}
    ds^2
    =
    -f(r)\,dt^2
    +\frac{dr^2}{g(r)}
    +h^2(r)d\Omega^2 ,
\label{eq:sphericalmetric}
\end{equation}
with
\begin{equation}
    d\Omega^2
    =
    d\theta^2+\sin^2\theta\,d\phi^2 .
\end{equation}
The coordinate $r$ is not assumed to be the areal radius. This point is
essential in the spherical sector because the prescribed $r^{-6}$ profile
refers to the radial coordinate in which the flat-space fractonic
configuration was derived. The invariant areal radius of the resulting
geometry is instead
\begin{equation}
    R=h(r).
\label{eq:general-areal-radius}
\end{equation}

For the effective spherical source, the conservation equation
$\nabla_\mu\widetilde T^\mu{}_r=0$ reads
\begin{equation}
    \widetilde p_r'
    +
    \frac{f'}{2f}
    \left(
        \widetilde\rho+\widetilde p_r
    \right)
    +
    2\frac{h'}{h}
    \left(
        \widetilde p_r-\widetilde p_t
    \right)
    =0 .
\label{eq:sphconservation}
\end{equation}
Since all components of the effective source carry the same $r^{-6}$
coordinate dependence, we seek power-law solutions
\begin{equation}
    h(r)=h_0r^s,
    \qquad
    f(r)=f_0r^q,
\label{eq:sphpowerlaw}
\end{equation}
with $h_0>0$ and $f_0>0$. The conservation equation gives
\begin{equation}
    q
    =
    -6\,
    \frac{
        4\lambda s-7\lambda-2s+2
    }{
        2\lambda-1
    } .
\label{eq:qsrelation}
\end{equation}

Equation~\eqref{eq:qsrelation} alone does not determine either exponent.
The remaining gravitational equations must be imposed simultaneously.
For the power-law ansatz, the radial equation is algebraic in $g(r)$,
with its coefficient proportional to
\begin{equation}
    s(q+s).
\label{eq:spherical-degeneracy}
\end{equation}
The case $s=0$ would give a sphere of constant radius. Its temporal and radial Einstein components coincide, in conflict with $\widetilde\rho+\widetilde p_r=-2\rho_F/3$. For $s\ne0$, this separates the system into a generic sector, $q+s\neq0$, and a
degenerate sector, $q+s=0$. The distinction is important because the
homogeneous contribution to $g(r)$ that can generate a throat survives
precisely in the degenerate case.

For completeness, the special value $s=2$ may also be checked directly.
It does not yield an additional nontrivial branch with $S_F>0$: in the
generic sector the equations force the source amplitude to vanish, while
the degenerate sector is compatible instead with $s=3$. We therefore do
not discuss $s=2$ further.

\subsection{The degenerate Rastall wormhole}
\label{subsec:rastall-wh}

We first consider
\begin{equation}
    q+s=0 .
\label{eq:degenerate-condition}
\end{equation}
In this case the radial field equation no longer determines $g(r)$.
Instead, it becomes an algebraic constraint. The complete set of
equations requires
\begin{equation}
    s=3,
    \qquad
    q=-3,
\label{eq:sqsolution}
\end{equation}
and
\begin{equation}
    S_Fh_0^2
    =
    \frac{3(2\lambda-1)}{7\lambda-2}.
\label{eq:SFh0-general}
\end{equation}
Combining this constraint with the conservation equation
\eqref{eq:qsrelation} gives
\begin{equation}
    \lambda=\frac78,
\label{eq:lambdawormhole}
\end{equation}
and fixes the source normalization relative to the radial scale,
\begin{equation}
    S_Fh_0^2=\frac6{11}.
\label{eq:SFh0constraint}
\end{equation}

The latter relation is part of the solution and must not be regarded as
an independent choice of normalization. The remaining field equation can
then be integrated as
\begin{equation}
    g(r)
    =
    \frac{2S_F}{27}\,
    r^{-4}
    \left(
        1-\frac{r_0^3}{r^3}
    \right),
\label{eq:g-worm-r}
\end{equation}
where $r_0>0$ parametrizes the integration constant for the throat solution. In areal coordinates the general radial function is $g^{RR}=4/11+C/R$. A finite throat requires $C<0$; $C=0$ gives the limit of the continuous family, and $C>0$ gives no throat. Together with
\begin{equation}
    h(r)=h_0r^3,
    \qquad
    f(r)=\frac{f_0}{r^3},
\label{eq:fhwormr}
\end{equation}
this gives the complete degenerate branch.

The geometrical meaning is most transparent in terms of the areal radius
\begin{equation}
    R=h_0r^3 ,
\label{eq:arealradius}
\end{equation}
and the scale
\begin{equation}
    R_0=h_0r_0^3 .
\label{eq:R0def}
\end{equation}
Using Eq.~\eqref{eq:SFh0constraint}, the metric becomes
\begin{equation}
    ds^2
    =
    -\frac{f_0h_0}{R}\,dt^2
    +
    \frac{11}{4}
    \frac{dR^2}{1-R_0/R}
    +
    R^2d\Omega^2 .
\label{eq:wormholemetric}
\end{equation}

Equation~\eqref{eq:wormholemetric} belongs to Zaslavskii's exact family \cite{Zaslavskii2005}. Writing $\widetilde p_r=-\kappa\widetilde\rho$ and $\widetilde p_t=\alpha\widetilde\rho$, Zaslavskii imposed $\alpha=(\kappa-1)/4$ to integrate the Einstein equations. Here compatibility fixes $\lambda=7/8$, and the transformed electric stresses give $\kappa=11/7$ and $\alpha=1/7$, satisfying that relation. With $d=1/\kappa=7/11$, his shape function $R_0+d(R-R_0)$ and squared lapse proportional to $1/R$ reproduce both metric functions.

Two consequences of the transformation to $R$ are worth making explicit.
First, the source amplitude $S_F$ no longer appears independently in the
geometry once Eq.~\eqref{eq:SFh0constraint} is imposed. Second, the
physical radial dependence of the density in this branch is
\begin{equation}
    \rho_F(R)
    =
    \frac{S_Fh_0^2}{R^2}
    =
    \frac{6}{11R^2}.
\label{eq:rho-areal-conical}
\end{equation}
Thus the $r^{-6}$ dependence derived in the flat-space coordinate becomes
an $R^{-2}$ profile in the invariant areal radius. The distinction is
important when interpreting the asymptotic geometry.

Writing Eq.~\eqref{eq:wormholemetric} in Morris--Thorne form
\cite{MorrisThorne1988,Visser1995},
\begin{equation}
    ds^2
    =
    -e^{2\Phi(R)}dt^2
    +
    \frac{dR^2}{1-b(R)/R}
    +
    R^2d\Omega^2 ,
\label{eq:MorrisThorne}
\end{equation}
gives
\begin{equation}
    e^{2\Phi(R)}
    =
    \frac{f_0h_0}{R},
\label{eq:redshiftworm}
\end{equation}
and
\begin{equation}
    b(R)
    =
    \frac7{11}R
    +
    \frac4{11}R_0 .
\label{eq:shapefunction}
\end{equation}
At $R=R_0$,
\begin{equation}
    b(R_0)=R_0,
\end{equation}
while
\begin{equation}
    b'(R_0)=\frac7{11}<1 .
\label{eq:flareout}
\end{equation}
The flare-out condition is therefore satisfied. Moreover,
\begin{equation}
    e^{2\Phi(R_0)}
    =
    \frac{f_0h_0}{R_0}>0 ,
\end{equation}
so no Killing horizon occurs at the throat.

The radial proper distance is
\begin{equation}
    \ell(R)
    =
    \pm
    \frac{\sqrt{11}}{2}
    \int_{R_0}^{R}
    \frac{dR'}
    {\sqrt{1-R_0/R'}} .
\label{eq:properdistanceworm}
\end{equation}
It is finite for every finite $R>R_0$. Close to the throat one finds
\begin{equation}
    R(\ell)-R_0
    \simeq
    \frac{\ell^2}{11R_0},
\label{eq:near-throat-proper}
\end{equation}
showing explicitly that the extension through $\ell=0$ is smooth and
that two copies of the exterior can be joined there. The region
$r<r_0$ is consequently absent from the completed wormhole geometry;
in particular, the location $r=0$ associated with the localized
flat-space configuration is excised by the throat.

Curvature invariants confirm the regularity of the throat. For
Eq.~\eqref{eq:wormholemetric},
\begin{equation}
    R
    =
    \frac{16}{11R^2},
\label{eq:RicciScalarWH}
\end{equation}
and
\begin{equation}
    R_{\mu\nu}R^{\mu\nu}
    =
    \frac{172}{121R^4}.
\label{eq:RicciSquaredWH}
\end{equation}
The Kretschmann scalar is
\begin{equation}
    R_{\mu\nu\rho\sigma}R^{\mu\nu\rho\sigma}
    =
    \frac{
        8\left(
            33R^2+8RR_0+24R_0^2
        \right)
    }{
        121R^6
    },
\label{eq:KretschmannWH}
\end{equation}
and therefore
\begin{equation}
    R_{\mu\nu\rho\sigma}R^{\mu\nu\rho\sigma}
    \big|_{R=R_0}
    =
    \frac{520}{121R_0^4}.
\label{eq:KretschmannThroat}
\end{equation}
All of these quantities are finite for $R_0>0$.

The wormhole is not asymptotically flat. Indeed,
\begin{equation}
    \frac{b(R)}{R}
    \longrightarrow
    \frac7{11}
    \qquad
    (R\rightarrow\infty),
\label{eq:basymptotic}
\end{equation}
while
\begin{equation}
    e^{2\Phi(R)}
    \sim
    \frac1R .
\label{eq:redshiftasymptotic}
\end{equation}
On a constant-time slice,
\begin{equation}
    dl^2
    \simeq
    \frac{11}{4}\,dR^2
    +
    R^2d\Omega^2 .
\end{equation}
Defining
\begin{equation}
    \varrho=\frac{\sqrt{11}}{2}R ,
\end{equation}
one obtains
\begin{equation}
    dl^2
    \simeq
    d\varrho^2
    +
    \frac4{11}\varrho^2d\Omega^2 .
\label{eq:conicalasymptotic}
\end{equation}
The spatial geometry therefore approaches a cone with a solid-angle
deficit equal to $7/11$ of the Euclidean solid angle. The temporal component scales as $g_{tt}\propto R^{-1}$, giving the asymptotic spacetime a self-similar form.

The lapse tends to zero at each end. For a radial null geodesic the affine distance to infinity grows as $\int^R dR'/\sqrt{R'}$ and diverges. The smooth throat thus connects stations at finite radius on either side \cite{Zaslavskii2005}.

The radial NEC violation takes a particularly simple form in the areal
coordinate. From Eq.~\eqref{eq:rho-areal-conical},
\begin{equation}
    \rho_F+p_r
    =
    -\frac{4}{11R^2}<0 .
\label{eq:WHoriginalNEC}
\end{equation}
At $\lambda=7/8$, the effective quantities are
\begin{equation}
    \widetilde\rho
    =
    \frac76\rho_F,
    \qquad
    \widetilde p_r
    =
    -\frac{11}{6}\rho_F,
    \qquad
    \widetilde p_t
    =
    \frac16\rho_F .
\label{eq:effective-conical-WH}
\end{equation}
Their null combinations coincide with those of the original source, as
required by Eq.~\eqref{eq:NECinvariance}. The radial NEC violation is
therefore not a special effect of the value $\lambda=7/8$; it is inherited
identically from the fracton-derived stress tensor.

The equatorial spatial section can be embedded in Euclidean three-space.
At $\theta=\pi/2$ and constant $t$,
\begin{equation}
    dl^2
    =
    \frac{11}{4}
    \frac{dR^2}{1-R_0/R}
    +
    R^2d\phi^2 .
\label{eq:equatorialslice}
\end{equation}
Comparison with
\begin{equation}
    dl^2=dR^2+R^2d\phi^2+dz^2
\end{equation}
gives
\begin{equation}
    \left(\frac{dz}{dR}\right)^2
    =
    \frac{7R+4R_0}{4(R-R_0)} .
\label{eq:embeddingeq}
\end{equation}
The embedding surface is vertical at $R=R_0$, as expected for a
wormhole throat. At large radius,
\begin{equation}
    \left(\frac{dz}{dR}\right)^2
    \longrightarrow
    \frac74 ,
\end{equation}
so the embedding itself approaches a cone. 

The conical behavior of this embedding will be compared directly with
the asymptotically flat general-relativistic branch below.

\subsection{The nondegenerate power-law family}
\label{subsec:spherical-continuous}

The solution above does not exhaust the spherical power-law system.
For
\begin{equation}
    s=3,
    \qquad
    q\neq-3,
\end{equation}
the nondegenerate field equations admit a continuous one-parameter
family. The Rastall parameter and source normalization are related to
$q$ by
\begin{equation}
    \lambda
    =
    \frac{q+24}{2q+30},
\label{eq:lambda-continuous}
\end{equation}
and
\begin{equation}
    S_Fh_0^2
    =
    \frac{18q}{q^2+24q-36}.
\label{eq:SF-continuous}
\end{equation}
The radial function is
\begin{equation}
    g(r)
    =
    -\frac{4}
    {h_0^2\left(q^2+24q-36\right)}
    \,r^{-4},
\label{eq:g-continuous}
\end{equation}
and the admissible range of this nondegenerate family is restricted by the signature and positivity requirements. In particular, $g(r)>0$ requires
$q^2+24q-36<0$, while $S_F>0$ implies $q<0$. Combining these conditions
gives
\begin{equation}
    -12-6\sqrt{5}<q<0.
\label{eq:q-nondegenerate-range}
\end{equation}
Within this interval, $q=-15$ must be excluded because the corresponding
Rastall parameter diverges, while $q=-3$ belongs to the degenerate branch
and is therefore not part of the present family.

Since no additional homogeneous term is present in
Eq.~\eqref{eq:g-continuous}, $g(r)$ has no finite zero and this family
does not contain a wormhole throat. In terms of
\begin{equation}
    R=h_0r^3 ,
\end{equation}
the metric takes the form
\begin{equation}
    ds^2
    =
    -\bar f_0 R^{q/3}dt^2
    -
    \frac{q^2+24q-36}{36}\,dR^2
    +
    R^2d\Omega^2 ,
\label{eq:continuous-areal}
\end{equation}
where $\bar f_0$ absorbs the constant power of $h_0$. The constant radial coefficient gives a spatial cone, with a flat spatial section at $q=-24$ ($\lambda=0$). In each case the areal radius has no minimum.

The limit $q\rightarrow-3$ is instructive. Equations
\eqref{eq:lambda-continuous} and \eqref{eq:SF-continuous} approach
\begin{equation}
    \lambda\longrightarrow\frac78,
    \qquad
    S_Fh_0^2\longrightarrow\frac6{11}.
\end{equation}
Nevertheless, the wormhole is not obtained simply by substituting
$q=-3$ into Eq.~\eqref{eq:g-continuous}. At that point the radial
equation becomes degenerate and acquires the additional homogeneous
contribution proportional to $r^{-7}$ displayed in
Eq.~\eqref{eq:g-worm-r}. It is this extra integration constant that
allows $g(r)$ to vanish at a finite radius and creates the throat.

The value $\lambda=7/8$ characterizes the degenerate spherical branch
that admits the additional integration constant responsible for
the formation of the wormhole throat.

\subsection{General-relativistic wormhole branch}
\label{subsec:GR-wormhole}

A second wormhole branch occurs at the general-relativistic value
\begin{equation}
    \lambda=1 .
\end{equation}
The field equations admit
\begin{equation}
    s=\frac52,
    \qquad
    q=0,
\label{eq:GR-sq}
\end{equation}
so the temporal metric component is constant. The radial function is
\begin{equation}
    g(r)
    =
    \frac{4}{25h_0^2}\,
    r^{-3}
    \left(
        1-\frac{r_1}{r}
    \right),
\label{eq:g-GR-r}
\end{equation}
where
\begin{equation}
    r_1
    =
    \frac53S_Fh_0^2 .
\label{eq:r1-GR}
\end{equation}

Introducing the areal radius
\begin{equation}
    R=h_0r^{5/2},
    \qquad
    R_1=h_0r_1^{5/2},
\label{eq:R-GR}
\end{equation}
and rescaling $t$, the metric becomes
\begin{equation}
    ds^2
    =
    -dt^2
    +
    \frac{dR^2}
    {1-\left(R_1/R\right)^{2/5}}
    +
    R^2d\Omega^2 .
\label{eq:GR-wormhole-metric}
\end{equation}
Its Morris--Thorne functions are
\begin{equation}
    \Phi(R)=0,
\end{equation}
and
\begin{equation}
    b(R)
    =
    R_1^{2/5}R^{3/5}.
\label{eq:GR-shape}
\end{equation}
Consequently,
\begin{equation}
    b(R_1)=R_1,
    \qquad
    b'(R_1)=\frac35<1,
\end{equation}
and
\begin{equation}
    \frac{b(R)}{R}
    =
    \left(
        \frac{R_1}{R}
    \right)^{2/5}
    \longrightarrow0 .
\end{equation}
This branch is therefore a regular, ultrastatic and asymptotically flat
wormhole.

This geometry belongs to the phantom-energy family obtained by Lobo
\cite{Lobo2005} for the equation-of-state parameter
\begin{equation}
    \omega=-\frac53 .
\end{equation}
Indeed, the Lobo shape function
\begin{equation}
    b(R)
    =
    R_1
    \left(
        \frac{R_1}{R}
    \right)^{1/\omega}
\end{equation}
reduces for $\omega=-5/3$ precisely to
Eq.~\eqref{eq:GR-shape}. In the present construction the relation
$p_r=-5\rho_F/3$ follows from the spherical Maxwell-like fracton
configuration.

The trace supplies an independent check on the lapse equation. For the
fracton-derived tensor at $\lambda=1$ the field equations reduce to
general relativity, and
\begin{equation}
    T=-2\rho_F
\end{equation}
implies
\begin{equation}
    R^t{}_t=0 .
\end{equation}
For a static lapse $N$ and proper radial distance $\ell$, this equation gives $R^2\,dN/d\ell=\mathrm{constant}$. Smooth reflection symmetry at the throat sets the constant to zero. In the power-law solution ultrastaticity follows directly from $q=0$ in Eq.~\eqref{eq:GR-sq}. The continuous family illustrates the distinction: at $q=-6$ it also has $\lambda=1$ and $R^t{}_t=0$, with $N\propto R^{-1}$ and no throat. The tangential relation
$p_t=\rho_F/3$ is simultaneously the one associated with the
$\omega=-5/3$ member of the same anisotropic phantom family.

The approach to flat space is slow: the geometric Misner--Sharp mass $b(R)/2$ grows as $R^{3/5}$. The spatial falloff therefore lies outside the usual finite-ADM-mass asymptotic class.

The physical radial falloff is again different from the coordinate
$r^{-6}$ profile. Since $R=h_0r^{5/2}$,
\begin{equation}
    \rho_F(R)
    \propto
    R^{-12/5}.
\label{eq:rho-GR-areal}
\end{equation}
The conical Rastall wormhole and the asymptotically flat GR wormhole
therefore realize the same coordinate-space fractonic stress pattern
through different relations between the embedding coordinate and the
areal radius.

The radial NEC violation is not localized near the throat in either
branch. For the conical $\lambda=7/8$ solution, the corresponding volume
integral grows linearly with the large-radius cutoff, while in the GR/Lobo
branch the faster falloff in Eq.~\eqref{eq:rho-GR-areal} gives an
asymptotic growth proportional to $R^{3/5}$. Thus neither geometry confines
the NEC-violating stress to a compact neighborhood of the throat.

\begin{figure}[htbp]
    \centering
    \includegraphics[width=0.65\textwidth]{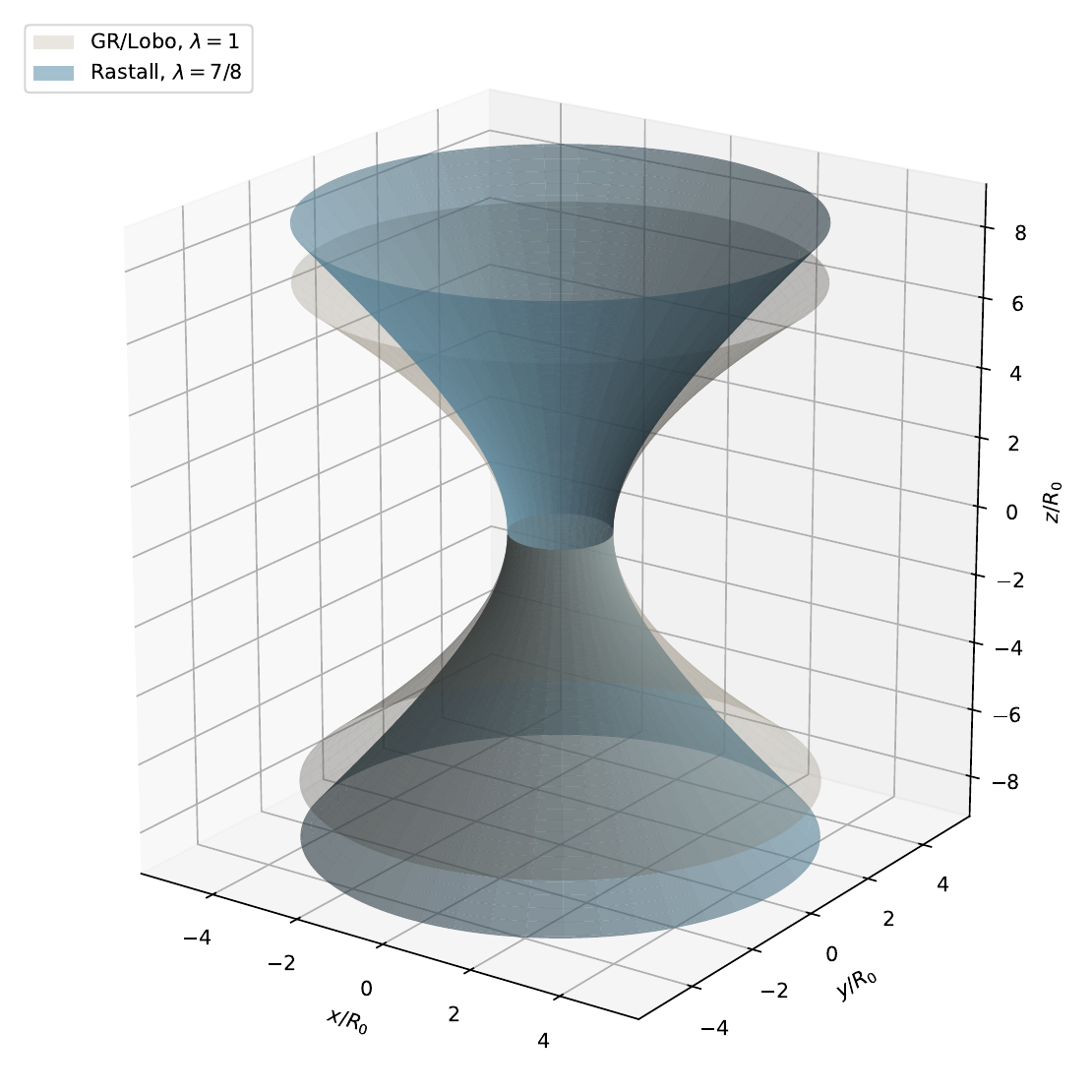}
    \caption{Superposed embedding diagrams of the equatorial spatial
sections of the two spherical wormhole branches, calculated from
$(dz/dR)^2=b(R)/[R-b(R)]$ and shown over the common interval
$R_0\leq R\leq5R_0$. The translucent surface represents the
asymptotically flat GR/Lobo branch ($\lambda=1$), with
$b(R)=R_0^{2/5}R^{3/5}$, while the more opaque surface represents the
conical Zaslavskii geometry selected at $\lambda=7/8$, with
$b(R)=(7/11)R+(4/11)R_0$. The surfaces share the same throat radius but
separate progressively away from it: the GR/Lobo embedding flattens
asymptotically, whereas the Rastall embedding approaches a finite conical
slope. All lengths are expressed in units of $R_0\equiv R_1$.}
\label{fig:wormhole-embedding-comparison}
\end{figure}

The contrast between the two spatial geometries is displayed directly in
Fig.~\ref{fig:wormhole-embedding-comparison}. Both surfaces are calculated
from the Morris--Thorne embedding relation
$(dz/dR)^2=b(R)/[R-b(R)]$, using the same throat radius $R_0$ and radial
range. Near the throat the profiles are similar, but they separate at
larger radius. The GR/Lobo surface progressively flattens because
$b(R)/R\to0$ and $dz/dR\to0$, whereas the $\lambda=7/8$ surface retains a
finite asymptotic slope, $(dz/dR)^2\to7/4$, reflecting its conical spatial
asymptotics.

The spherical analysis consequently has a richer structure than a single
solution selected by the field equations. Within the power-law ansatz,
the generic $s=3$ sector forms a continuous Rastall family without a
throat. Its degenerate value $q=-3$ admits an additional integration
constant and yields the conical wormhole at $\lambda=7/8$, with
$S_Fh_0^2=6/11$. A distinct branch at $\lambda=1$ reproduces the known
asymptotically flat Lobo wormhole with $\omega=-5/3$, now supported by the
stress relations generated by the Maxwell-like fracton configuration.

The two areal density profiles quantify the role of the radial map $R=h(r)$ in the gravitational embedding.

\section{Conclusions}
\label{sec:conclusions}

In this work, we have explored the gravitational manifestations of anisotropic stresses generated by static electric configurations of a Maxwell-like fracton gauge theory. The tensorial character of the electric field provides a common origin for the distinct matter distributions arising under cylindrical and spherical symmetries. Their incorporation into the Rastall field equations reveals a rich interplay between stress anisotropy, gravitational coupling, causal structure, and spacetime asymptotics.

The cylindrical sector exhibits a particularly restrictive compatibility between the matter source and the gravitational geometry. The equality of the radial and azimuthal tensions, together with the positive longitudinal pressure, constrains the longitudinal metric function and leads to two discrete values of the Rastall parameter. The corresponding solutions possess markedly different causal structures. For a positive radial integration constant, the lower branch describes a black string with a regular nonextremal Killing horizon shielding a spacelike curvature singularity, whereas the upper branch contains a timelike singularity within a static region bounded by a cosmological-type horizon.

A distinctive feature of the black-string solution is its radial Kasner--Levi-Civita asymptotic geometry. The decay of the fractonic energy density allows the exterior curvature to become dominated by its vacuum Weyl contribution at large distances. The asymptotic metric retains the anisotropy selected by the compatibility conditions, with a contracting longitudinal direction and an expanding azimuthal direction. The fractonic stress pattern thus determines not only the admissible gravitational couplings but also the anisotropic vacuum behavior approached by the black-string exterior.

The spherical sector displays a different mechanism of geometric selection. Within the power-law metric ansatz, the field equations admit a continuous family without a throat and two distinct wormhole branches. At a degenerate value of the Rastall parameter, the radial field equation admits an additional homogeneous contribution whose integration constant determines the throat radius. The resulting geometry has conical spatial asymptotics and coincides with a particular member of Zaslavskii's phantom-wormhole family. In the general-relativistic limit, the spherical fractonic stresses reproduce the ultrastatic member of Lobo's family characterized by a radial equation-of-state parameter of minus five thirds.

The recovery of these two classical wormhole geometries is particularly interesting from the perspective of their matter content. The pressure relations originally introduced through phenomenological equations of state acquire a common field-theoretical motivation through the eigenvalue structure of the fractonic electric tensor. In the conical branch, the integrability condition underlying Zaslavskii's solution follows from the effective pressure ratios selected by the gravitational equations. In the general-relativistic branch, the original fractonic stresses directly reproduce the anisotropic matter distribution supporting Lobo's ultrastatic wormhole.

The energy conditions further distinguish the cylindrical and spherical configurations. While the cylindrical fractonic source satisfies the null energy condition, its spherical counterpart intrinsically violates the radial null energy condition. The metric-proportional Rastall correction preserves these null contractions, so that the exotic matter requirement of both wormhole geometries can be traced directly to the anisotropy of the spherical electric field.

Taken together, our results connect the symmetry-dependent stresses of a higher-rank gauge theory to gravitational solutions with remarkably different causal and asymptotic properties. The discrete selection of black-string branches and the field-theoretical realization of two classical phantom-wormhole families illustrate complementary aspects of this connection. Extending the present construction to a dynamical coupling between fractonic gauge fields and curved spacetime constitutes a natural direction for future investigations.

\acknowledgments{We acknowledge the financial support provided by the Conselho Nacional de Desenvolvimento Cient\'{\i}fico e Tecnol\'{o}gico (CNPq) and Funda\c{c}\~{a}o Cearense de Apoio ao Desenvolvimento Cient\'{\i}fico e Tecnol\'{o}gico (FUNCAP). This study
was financed in part by the Coordena\c{c}\~{a}o de Aperfei\c{c}oamento de Pessoal de N\'{\i}vel Superior - Brasil (CAPES) - Finance Code 001.}

\bibliography{RefFrac}

\end{document}